# Evaluating the Impact of Gender on Facial Expression Recognition

Abdul-Qadir Mohammed
Department of Computer Science
Winston-Salem State University
Winston-Salem, NC USA
amohammed116@rams.wssu.edu

Mustafa Atay
Department of Computer Science
Winston-Salem State University
Winston-Salem, NC USA
ataymu@wssu.edu

***Abstract—*** **Facial expression recognition (FER) is a critical technology with applications in healthcare, security, and media. However, variations in facial images and biased datasets, particularly concerning gender, often lead to inconsistent predictions. This research evaluates the impact of gender on FER using five deep learning models: Sequential, ResNet-50, DenseNet, MobileNetV2, and InceptionV3. These models were trained and tested on male-only, female-only, and mixed datasets to identify gender bias, determine which algorithms mitigate bias most effectively, and understand which facial expressions are more susceptible to bias. The study employs bias measures like accuracy difference, F-1 score difference and disparate impact. The findings aim to contribute to the development of fairer and more accurate FER systems by addressing gender bias and improving recognition across diverse demographic groups.**

## I. Introduction

Facial Expression Recognition (FER) has become an essential technology in fields like human-computer interaction, security, and psychological research. By analyzing facial cues to interpret human emotions, FER systems improve communication and decision-making, providing substantial societal and technological advantages. However, these systems' effectiveness is often hindered by inherent biases, especially gender bias, which can result in distorted outcomes and misinterpretations.

Gender bias in FER refers to the consistent differences in system performance across various gender groups. This bias can appear in several forms, such as higher error rates in detecting emotions for one gender over another. Such biases not only compromise the reliability of FER systems but also reinforce stereotypes and inequalities, highlighting the importance of addressing these issues in the development and implementation of FER technologies.

This study introduces several unique aspects that distinguish it from previous research in facial expression recognition (FER), particularly in addressing gender bias. The research employs unique dataset configurations, including male-only, female-only, balanced, male-dominant, and female-dominant datasets, enabling a comprehensive evaluation of how dataset composition impacts model performance and gender bias [1, 3]. Furthermore, the study explores the impact of balanced vs. imbalanced datasets [5][3]. Additionally, the study uniquely evaluates five deep learning models (Sequential, ResNet-50, DenseNet, MobileNetV2, and InceptionV3) simultaneously, benchmarking their performance in mitigating gender bias and highlighting their strengths and weaknesses [4][5]. Besides conventional bias metrics such as accuracy difference and disparate impact, this study introduces F-1 score difference as a novel bias metric, providing a nuanced understanding of performance disparities across gender groups by considering harmonic mean of precision and recall, offering deeper insights into fairness and accuracy [2]. The research also delves into emotion-specific gender bias, identifying which facial expressions (e.g., happiness, fear, disgust) are more susceptible to bias, These unique aspects set this study apart, providing a detailed and actionable understanding of gender bias in FER systems [1][5] [3].

## II. Background and related work

### *A. Background*

The literature on facial expression recognition highlights the challenges posed by biased datasets and the resulting inconsistencies in prediction accuracy [6]. Studies have shown that demographic bias can significantly impact the performance of FER systems, leading to unequal treatment of different demographic groups. This issue is particularly concerning in contexts where FER is used for decision-making processes, such as in security or healthcare settings [5]. Recent research has focused on understanding and mitigating these biases by employing various deep learning algorithms [6]. The selected algorithms for this study—Sequential, ResNet-50, DenseNet, MobileNetV2, and InceptionV3—have been benchmarked for their performance in facial expression recognition. These models are trained and tested on male-only, female-only, and mixed datasets to evaluate their effectiveness in addressing gender bias [4][10][13]. The exploration of demographic bias in facial expression recognition is crucial for developing fairer and more accurate systems. By examining the impact of gender on FER across different deep learning models, this research aims to contribute to the broader discourse on fairness and ethics in artificial intelligence. The findings are expected to provide valuable insights into the design and implementation of FER technologies, ensuring that they perform consistently across diverse demographic groups [5]. In the following, we will delve into the related work on facial expression recognition, focusing on the challenges of gender bias and the methodologies employed to address these issues.

### *B. Demographic Bias in Facial Expression Recognition*

Facial expression recognition (FER) systems have become increasingly prevalent in various sectors, including healthcare, technology, security, and media, due to their ability to automatically detect and categorize facial expressions and emotions. However, the effectiveness of these systems is often compromised by demographic biases present in the datasets used for training [4]. Demographic bias refers to the unequal performance of machine learning models across different demographic groups, which can lead to unfair treatment and discrimination [5][10]. One of the primary sources of demographic bias in FER systems is the composition of the training datasets. Many datasets used in training the ML models are not representative of the diverse population they are intended to serve. For instance, datasets may have an overrepresentation of certain demographic groups, such as a particular gender or ethnicity, leading to models that perform well for those groups but poorly for others [4]. This imbalance can result in models that are less accurate and less reliable when applied to underrepresented groups [5][10]. Gender bias is a specific type of demographic bias that has been studied in the context of FER [4]. Researchers have pointed out that gender bias can impact the performance of FER systems, leading to unequal treatment of male and female subjects. This issue concerns applications where FER is used for decision-making processes, such as in security or healthcare settings, where biased outcomes can have serious implications [5].

### *C. Selected Deep Learning (DL) Algorithm*

This study utilizes five deep learning models for facial expression recognition:

Sequential, ResNet-50, DenseNet, MobileNetV2, and InceptionV3. These models were selected based on their benchmarking performance for overall facial expression recognition accuracy. Vision Transformers (ViTs) is excluded due to its high computational demands and the study’s focus on benchmarking widely adopted CNN architectures.

**Sequential Model**: This is a simple, linear stack of layers in a neural network, where each layer has exactly one input tensor and one output tensor. It is often used for straightforward neural network architectures [1].

**ResNet-50**: ResNet-50 is a deep residual network that consists of 50 layers. It is known for its ability to train very deep networks by using residual learning, which helps in mitigating the vanishing gradient problem [5].

**DenseNet**: DenseNet, or Dense Convolutional Network, connects each layer to every other layer in a feed-forward fashion. This model is efficient in terms of parameter usage and is known for its ability to strengthen feature propagation and encourages feature reuse [1].

TABLE I. DATASET CONFIGURATIONS

| KDEF | Training | | Testing/Validation | |
| --- | --- | --- | --- | --- |
| **Overall** | **# Males** | **#Females** | **# Males** | **# Females** |
| Mixed-trained & validated | 1194 | 1155 | 298 | 288 |
| Male-trained vs Male-validated | 1194 | 0 | 298 | 0 |
| Male-trained vs Female-validatied | 1194 | 0 | 0 | 288 |
| Female-trained vs Female-validated | 0 | 1155 | 0 | 288 |
| Female-trained vs Male-validated | 0 | 1155 | 298 | 0 |
| Balalanced-trained vs Maled-validated | 1120 | 1120 | 280 | 0 |
| Balalanced-trained vs Female-validated | 1120 | 1120 | 0 | 280 |
| MaleDominant-trained vs Male-validated | 980 | 420 | 298 | 0 |
| MaleDominant-trained vs Female-validated | 980 | 420 | 0 | 288 |
| FemaleDominant-trained vs Male-validated | 420 | 980 | 298 | 0 |
| FemaleDominant-trained vs Female-validated | 420 | 980 | 0 | 288 |

**MobileNetV2**: MobileNetV2 is a lightweight deep learning model designed for mobile and edge devices. It uses depth wise separable convolutions to reduce the number of parameters and computational cost, making it efficient for real-time applications [5].

**InceptionV3**: InceptionV3 is a convolutional neural network that is part of the Inception family. It is known for its complex architecture that includes multiple types of convolutions and pooling operations, allowing it to capture a wide range of features [5].

These models are trained and tested on male-only, female-only, and mixed datasets, with fine-tuned hyperparameters to optimize performance [1]. The experimentation involves three phases: training, testing, and performance assessment, using performance measures such as accuracy, precision, recall, and F-1 score, alongside bias metrics like accuracy difference and F-1 score difference [5].

### *D. Selected Facial Expression Image Database*

The Karolinska Directed Emotional Faces (KDEF) image database is a widely used resource in FER research, providing a comprehensive collection of facial expressions across various emotions. KDEF database contains 4900 images with 7 facial expressions (happy, sad, surprised, angry, disgust, afraid and neutral). Participants are 35 males and 35 females with images taken at 5 different angles. Its structured and diverse nature makes it an invaluable tool for training and evaluating FER models.

This research study aims to evaluate the impact of gender bias on FER by employing the deep learning models and the KDEF database. By systematically analyzing the performance of these models across gender-diverse datasets, the study seeks to uncover the extent of gender bias [1].

## III. SYSTEM DESIGN & DEVELOPMENT

The proposed system architecture for facial expression recognition (FER) is designed to evaluate gender bias and improve fair performance across diverse demographic groups. This system leverages advanced deep learning models and robust data handling techniques to enhance the accuracy and fairness of FER systems [7]. Balanced datasets ensured equal samples per emotion class (e.g., 200 images each for happiness, anger) and gender (50% male, 50% female). Imbalanced datasets skewed gender ratios (e.g., 80% male, 20% female) while retaining class balance.

## *A. System Architecture Workflow*

**Data Collection and Preprocessing**: Use datasets with male-only, female-only, and mixed-gender samples to mitigate gender bias. Then, apply data augmentation techniques like rotation and scaling to improve model robustness.

**Face Detection and Landmark Identification**: Implement algorithms such as Haar cascades or CNNs for face detection. Use Active Shape Models (ASM) or Active Appearance Models (AAM) for identifying facial landmarks.

**Feature Extraction**: Analyze geometric relationships between landmarks and use texture-based methods to capture facial expression features.

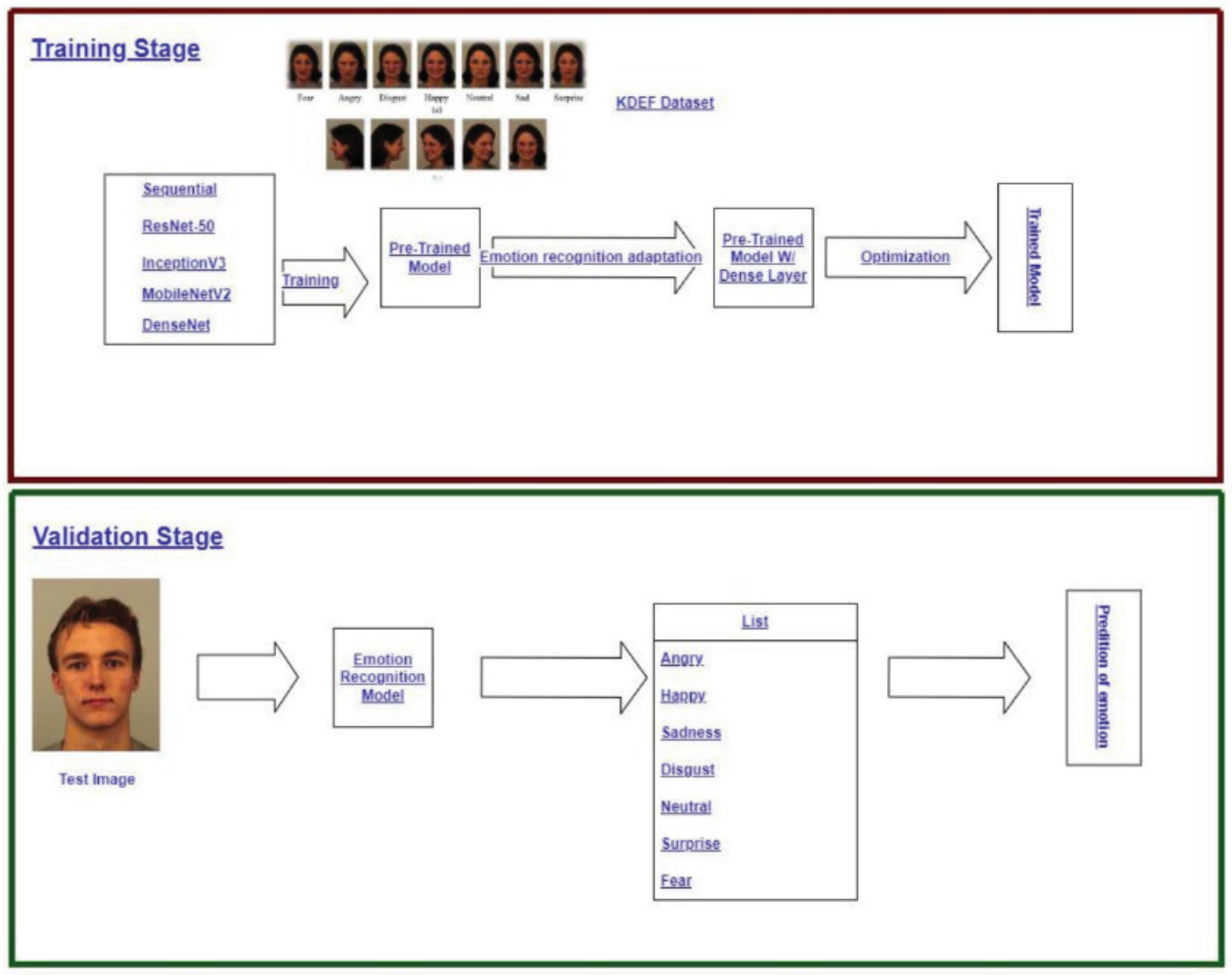

Fig. 1. System Architecture

**Model Selection and Training**: Employ deep learning models like Sequential, ResNet-50, DenseNet, MobileNetV2, and InceptionV3. Conduct training, testing, and performance assessment using performance measures and bias metrics.

**Expression Classification**: Use classification models such as SVMs or CNNs to recognize expressions like happiness, sadness, and anger.

**Post-Processing and Interpretation**: Integrate classified expressions into applications for insights or actions, ensuring ethical and fair use of FER technologies.

**Bias Evaluation**: Evaluate models using metrics like accuracy difference and F-1 score difference to identify and mitigate gender bias.

This proposed system aims to advance understanding of gender bias in FER systems and provide insights for developing fairer and more accurate technologies [1].

## *B. Evaluation Plan*

The evaluation plan for this research on facial expression recognition bias aims to systematically assess the impact of gender bias across various deep learning models. The plan is to ensure comprehensive analysis and validation of the study’s objective, determining whether any bias exists across various deep learning models. We adopted the below methodology for conducting bias experimentation in facial expression recognition following the similar research studies in the literature [11] and extending their techniques.

**Balanced and Diverse Datasets**: Utilize male-only, female-only, and mixed-gender balanced and imbalanced datasets to ensure diverse representation. This includes both balanced and imbalanced datasets to evaluate the impact of dataset composition on model performance and bias.

**Data Augmentation**: Apply techniques such as rotation, scaling, and flipping to enhance dataset diversity and improve model robustness [8].

**Algorithm Selection**: Employ five deep learning algorithms—Sequential, ResNet-50, DenseNet, MobileNetV2, and InceptionV3— which are selected for their benchmarking performance in FER.

**Benchmarking**: The benchmarking process involves algorithmic evaluation, where the strengths and weaknesses of each model are analyzed in the context of gender bias, by systematically comparing the performance of different algorithms across various datasets ( Male-Only, Female-Only, Balanced, etc. ) [4].

**Training Phases**: Conduct training in three phases: training, testing, and performance assessment. Each algorithm will be trained using the specified datasets, with fine-tuned hyperparameters to optimize performance.

**Performance Measures**: Evaluate model performance using F-1 score to provide a comprehensive assessment of each algorithm's effectiveness.

**Bias Metrics**: Use bias metrics such as accuracy difference and F1-score difference to identify and quantify gender bias in the models [9].

**Algorithmic Evaluation**: Assess which algorithms are most effective in mitigating gender bias by comparing their performance across different datasets and demographic groups.

**Result Integration**: Analyze the classified facial expressions to provide insights or take actions based on the recognized emotions. This step involves integrating results into applications like adaptive learning systems or real-time audience analysis.

**Ethical Considerations**: Address fairness and ethics by ensuring that FER technologies do not perpetuate societal biases, contributing to responsible AI development [9].

**Comprehensive Reporting**: Document the findings, highlighting the existence and extent of gender bias in FER systems. Provide actionable insights for developing fairer and more accurate FER technologies.

## *C. System Setup*

The modules of the above workflow interact through a seamless pipeline, supported by Anaconda, which ensure the integration of essential machine learning and deep learning libraries.

The experimentation is conducted using a Dell G16 7620 laptop. The system can conduct FER experimentation equipped with a 12th Gen Intel® Core ™ i7 processor. The system is also equipped with a NVIDIA GeForce RTX 3050 Ti GPU in order to handle the heavy processing requirements for FER experimentation.

### *D. Performance and Bias Metrics*

Besides using F-1 score for measuring performance, the following metrics were utilized to gain further insights into bias between balanced and imbalanced datasets:

**F-1 Score**: The F-1 score is a crucial metric used to evaluate the performance of facial expression recognition (FER) systems, particularly in assessing bias across different facial emotions. It is the harmonic mean of precision and recall, providing a balanced measure of a model's accuracy, especially in cases where the class distribution is imbalanced. The F-1 score helps assess a model's accuracy by considering both false positives and false negatives, offering a comprehensive performance metric [2].

$$\boldsymbol{F1\ Score} = \frac{2}{\frac{1}{Percision} + \frac{1}{Recall}} = \frac{2 \times Percision \times Recall}{Percision + Recall} \tag{1}$$

**F-1 Score Difference**: F-1 Score difference is used in this research study as a bias metric that allows comparison of performance across deep learning models and emotions for each gender. We calculate this as the difference in F-1 score averages across male and female groups. F1-score difference complements traditional fairness metrics by penalizing models that sacrifice recall for precision (or vice versa) in specific gender groups, offering a holistic view of bias.

$$= \frac{2 \times Percision_1 \times Recall_1}{Percision_1 + Recall_1} - \frac{2 \times Percision_2 \times Recall_2}{Percision_2 + Recall_2} \tag{2}$$

**Accuracy Difference**: This metric measures the performance gap between different gender groups. A positive accuracy difference indicates a potential bias favoring slice 1 over slice 2, while a negative value indicates a potential bias in favoring slice 2 over slice 1. Zero value indicates no bias in between slice 1 and slice 2 [12].

$$= \frac{tp_1 + tn_1}{n_1} - \frac{tp_2 + tn_2}{n2} \tag{3}$$

The analysis of gender bias in facial expression recognition (FER) systems reveals significant insights into the performance disparities across different training models

## IV. EXPERIMENTATION

After testing several image databases including CK+, FER2013 and KDEF, it became clear that datasets need to be well-annotated with demographic information to conduct thorough bias evaluations and develop fair FER technologies. We found that the KDEF image database provided the most reliable results across all models and various evaluations. This allowed us to move forward with preparing datasets for our gender bias experiments. We created five distinct datasets from KDEF: male-only, female-only, balanced, male-dominant, and female-dominant. This approach ensured a diverse representation, enabling us to assess how dataset composition affects gender bias in models.

TABLE II. OVERALL F-1 SCORES FOR ALL DL MODELS

| Overall | Sequential | DenseNet | ResNet50 | MobileNetV2 | InceptionV3 |
| --- | --- | --- | --- | --- | --- |
| **Mixed** | 91% | 90% | 91% | 82% | 68% |
| **M vs M** | 92% | 89% | 89% | 77% | 45% |
| **M vs F** | 76% | 79% | 81% | 64% | 62% |
| **F vs F** | 90% | 86% | 82% | 72% | 63% |
| **F vs M** | 70% | 68% | 61% | 65% | 43% |
| **Bal vs M** | 92% | 93% | 80% | 20% | 50% |
| **Bal vs F** | 89% | 94% | 82% | 15% | 60% |
| **MD vs M** | 97% | 96% | 97% | 14% | 51% |
| **MD vs F** | 97% | 98% | 98% | 14% | 58% |
| **FD vs M** | 98% | 97% | 100% | 14% | 62% |
| **FD vs F** | 94% | 98% | 94% | 14% | 59% |
| **AVERAGE** | **90%** | **90%** | **87%** | **41%** | **56%** |

### *A. Experimental Design*

The experiment was conducted by first setting up a high-performance computer with a powerful processor and GPU to handle the processing requirements for facial expression recognition (FER). A Python environment was established using Jupyter Notebook for flexibility in model parameter tuning, dataset preprocessing, and evaluation, with Anaconda managing the environment and integrating essential libraries. The deep learning algorithms selected for their performance in FER tasks included Sequential, ResNet-50, DenseNet, MobileNetV2, and InceptionV3.

The experimentation was conducted in three phases: training, testing, and performance assessment, with each algorithm trained using specified datasets and hyperparameters fine-tuned. The base model setup involved initializing with pre-trained weights from ImageNet, customizing the model with layers to prevent overfitting, and compiling it with an Adam optimizer and categorical cross-entropy loss function. A model checkpoint callback was configured to save the best model based on validation accuracy, and models were trained for 75 epochs.

Performance was evaluated using accuracy, precision, recall, and F-1 score, while algorithmic evaluation assessed the effectiveness of algorithms in mitigating gender bias. Bias metrics such as accuracy difference and F1-score difference were used to identify and quantify gender bias. Post-processing involved analyzing classified expressions for insights or actions, integrating results into applications like adaptive learning systems. Finally, findings were documented to highlight gender bias in FER systems and provide insights for developing fairer and more accurate FER technologies.

### *B. Gender Bias Across Deep Learning Models*

The analysis of overall F-1 scores for various deep learning models, as presented in Table II, offers valuable insights into how these models perform when trained on balanced datasets versus those trained on male-only or female-only data. Both the Sequential and DenseNet models consistently achieve high performance, each with an average F-1 score of 90%, indicating their effectiveness in managing gender imbalances and maintaining strong results across both mixed and gender-specific datasets.

TABLE III. F-1 SCORES DIFFERENCES FOR ALL DL MODELS

| Overall | Sequential | DenseNet | ResNet50 | MobileNetV2 | InceptionV3 |
|---|---|---|---|---|---|
| M vs M | 16% | 10% | 8% | 13% | -17% |
| M vs F | | | | | |
| F vs F | -20% | -18% | -21% | -7% | -20% |
| F vs M | | | | | |
| Bal vs M | 3% | -1% | -2% | 5% | -10% |
| Bal vs F | | | | | |
| MD vs M | 0% | -2% | -1% | 0% | -7% |
| MD vs F | | | | | |
| FD vs M | 4% | -1% | 6% | 0% | 3% |
| FD vs F | | | | | |
| AVERAGE | 1% | -2% | -2% | 2% | -10% |

Conversely, MobileNetV2 encounters significant difficulties, achieving an average F-1 score of only 41%. This model particularly struggles with imbalanced scenarios, highlighting its sensitivity to dataset composition, which affects its generalization capabilities. MobileNetV2’s efficiency-focused design (depth wise separable convolutions) limits its capacity to capture subtle expression features, particularly in imbalanced scenarios where underrepresented groups lack sufficient training samples. Similarly, InceptionV3, with an average F-1 score of 56%, delivers moderate performance but also faces challenges in handling imbalanced gender datasets.

ResNet50, with an average F-1 score of 87%, outperforms MobileNetV2 and InceptionV3 but still exhibits some sensitivity to gender imbalances, especially in female vs. male context. These findings emphasize the critical role of dataset balance and model architecture in achieving high F-1 scores, suggesting that certain models may need further tuning or data augmentation to effectively reduce gender bias. Overall, the disparities observed highlight the necessity for careful model selection and dataset preparation in FER systems to ensure fair performance across different demographic groups.

The research assesses the performance and gender bias of five deep learning models—Sequential, ResNet-50, DenseNet, MobileNetV2, and InceptionV3—in facial expression recognition (FER). The Sequential model effectively reduces bias, achieving an average F-1 score delta of 1%, which suggests balanced predictions across gender datasets. Nonetheless, it shows a preference for male data in male vs. female comparisons, balanced by a preference for female data in female vs. male scenarios.

As shown in Table III, InceptionV3 demonstrates a notable gender bias, favoring female data with an average F-1 score delta of -10%, and faces significant challenges with male data, particularly in male vs. male and female vs. male comparisons. DenseNet and ResNet50 exhibit minor biases towards female data, each with an average F-1 score delta of -2%, while MobileNet shows a slight bias towards male data with an average 2% F-1 score delta. These results reveal varying levels of gender bias across the models, highlighting the necessity for careful model selection and dataset balancing to achieve fair and accurate FER. The study emphasizes the importance of ongoing research to address these biases and enhance the fairness of FER systems.

TABLE IV. F-1 SCORES DIFFERENCES FOR ALL DL MODELS

| Overall | KDEF | F-1 Delta |
|---|---|---|
| Mixed-trained & validated | 84% | |
| Male-trained vs Male-validated | 78% | 6% |
| Male-trained vs Female-validatied | 72% | |
| Female-trained vs Female-validated | 79% | -17% |
| Female-trained vs Male-validated | 61% | |
| Balalanced-trained vs Maled-validated | 67% | -1% |
| Balalanced-trained vs Female-validated | 68% | |
| MaleDominant-trained vs Male-validated | 71% | -2% |
| MaleDominant-trained vs Female-validated | 73% | |

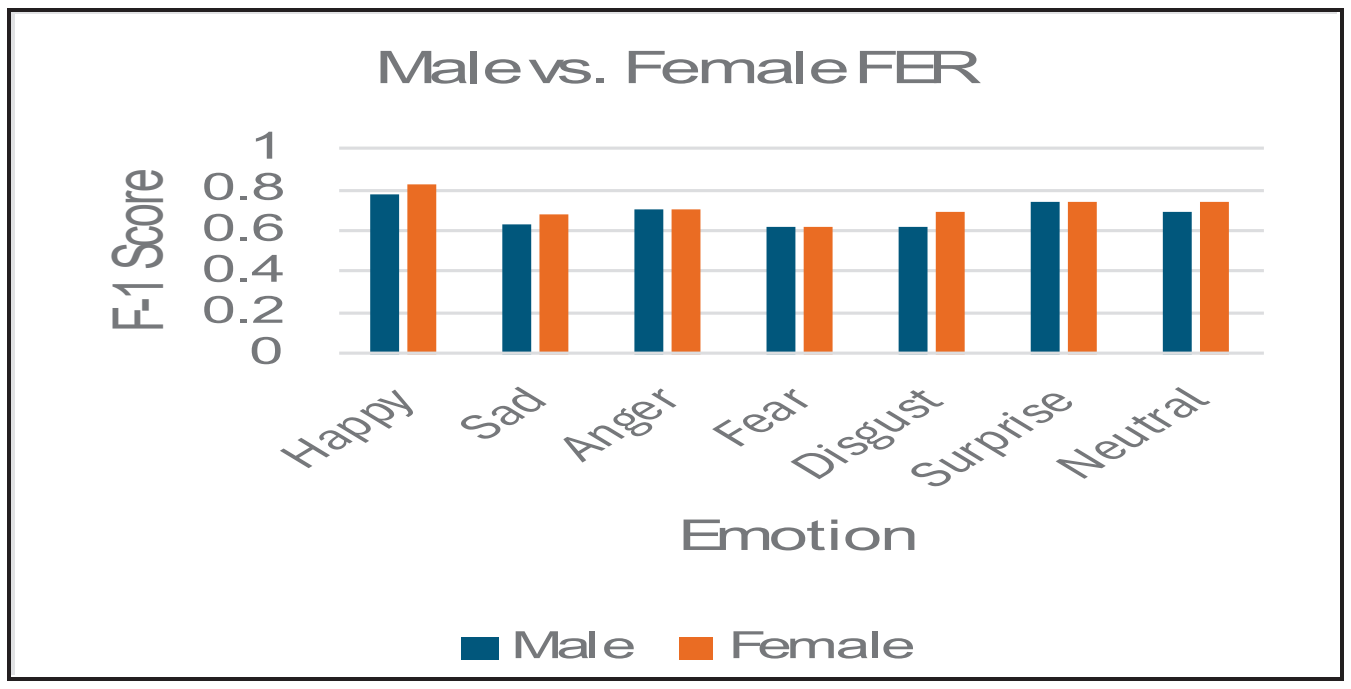

Fig. 2. F-1 score across each tested emotion

## *C. Gender Bias Across Balanced and Imbalanced Datasets*

Table IV offers an analysis of how deep learning models perform in facial expression recognition (FER) when applied to both balanced and imbalanced datasets, focusing on the F-1 score differences across different scenarios. Imbalanced datasets present challenges, notably with a significant negative F-1 delta of -17% in the scenario where models trained on female-only data, indicating poorer performance due to potential gender-specific bias or lack of adequate representation in the training data.

Conversely, the male-trained scenario shows a positive delta of 6%, suggesting that male-only datasets might experience a slight performance improvement, possibly due to better representation or model adjustments. Balanced datasets, as demonstrated in scenarios where balanced-trained models are validated on both female and male data, exhibit a minimal delta of -1%, indicating that such datasets effectively reduce gender bias and ensure more consistent performance across genders. In male-dominant scenarios (MD vs M and MD vs F), a small delta of -2% is observed, suggesting that training on diverse datasets with varied models can slightly affect performance but generally promotes balanced outcomes. These findings emphasize the critical role of balanced datasets in minimizing gender bias and improving model performance across different demographic groups, while also highlighting the necessity for careful dataset composition and model tuning to achieve fair results in FER systems.

### *D. Experimental Results*

This research has made significant strides in understanding and addressing gender bias in facial expression recognition (FER) systems. By employing a range of deep learning models, including Sequential, ResNet-50, DenseNet, MobileNetV2, and InceptionV3, we have systematically evaluated the performance and fairness of these algorithms across diverse datasets.

The findings underscore the existence of gender bias in FER systems, highlighting the need for more equitable machine learning models that perform consistently across different demographic groups. Through comprehensive experimentation and analysis, this study provides actionable insights for developing fairer and more accurate FER technologies. The implications of this research extend beyond the technical domain, contributing to the broader discourse on fairness and ethics in artificial intelligence.

Firstly, the research indicates that using balanced datasets leads to minimal differences in F-1 scores, suggesting more equal performance across genders. For example, when comparing balanced datasets with female (Bal vs F) and male (Bal vs M) data, the F-1 score difference is -1%, whereas models trained solely on male or female data show F-1 score differences of 6% and -17%, respectively.

This implies that balanced datasets are effective in reducing gender bias, ensuring consistent performance across various demographic groups. Secondly, the balanced trained model exhibits a slight negative accuracy difference of -1.2%, indicating more equitable performance across genders. The balanced dataset achieves closer parity than other training models, underscoring its effectiveness in bias reduction. Lastly, in the realm of emotion recognition, particularly for happiness, balanced datasets show a 0% F-1 score difference in both Bal vs M and Bal vs F scenarios. This uniformity across emotions further supports the notion that balanced datasets aid in fairer emotion recognition across diverse demographic groups.

## V. Conclusions

This research has advanced the understanding of gender bias in facial expression recognition (FER) systems by evaluating the performance and fairness of deep learning models like Sequential, ResNet-50, DenseNet, MobileNetV2, and InceptionV3 across various datasets. The study confirms the presence of gender bias in FER systems, emphasizing the need for equitable machine learning models that perform consistently across demographics. Through detailed experimentation, the research offers practical insights for creating fairer and more accurate FER technologies, contributing to the broader discussion on AI fairness and ethics.

Overall, these findings highlight the essential role of balanced datasets in minimizing gender bias in FER systems, resulting in more equitable and accurate outcomes. Additional insights were gained beyond the study of gender bias when examining the resulting F-1 scores and their differences across genders.

Future research should expand datasets to include more demographic variables like age and ethnicity for a comprehensive understanding of bias. Exploring ensemble learning techniques could improve model robustness and bias mitigation. Additionally, real-world applications of these models should be examined with a focus on ethical deployment. Collaboration with interdisciplinary teams, including ethicists and social scientists, is essential for developing FER systems that are both technically and socially responsible.

## Acknowledgment

This research is funded by NSF Award #1900087. Any opinions, findings, and conclusions or recommendations expressed in this material are those of the author(s) and do not necessarily reflect the views of NSF.